\documentclass[letterpaper,journal]{IEEEtran}
\usepackage{amsmath,amsfonts,graphicx,algorithm,algorithmic,array}
\newdimen\NBLheavyrule\NBLheavyrule=0.08em\newdimen\NBLlightrule\NBLlightrule=0.05em
\newdimen\NBLaboverule\NBLaboverule=0.4ex\newdimen\NBLbelowrule\NBLbelowrule=0.65ex
\def\toprule{\noalign{\hrule height\NBLheavyrule\vskip\NBLbelowrule}}
\def\midrule{\noalign{\vskip\NBLaboverule\hrule height\NBLlightrule\vskip\NBLbelowrule}}
\def\bottomrule{\noalign{\vskip\NBLaboverule\hrule height\NBLheavyrule}}
\usepackage{cite}
\newcommand{\NBLauthorblock}{\author{Bozhi~Wang and Min~Lin\thanks{This work has been submitted to the IEEE for possible publication. Copyright may be transferred without notice, after which this version may no longer be accessible.}\thanks{The authors are with the School of Communication and Information Engineering, Shanghai University, Shanghai 200444, China.}}}
\newcommand{\NBLheadauthors}{Wang and Lin: }
\newcolumntype{L}[1]{>{\raggedright\arraybackslash}p{#1}}
\newcommand{\est}[1]{\ifmmode #1^{*}\else #1\textsuperscript{*}\fi}
\newcommand{\fig}[2][\columnwidth]{\includegraphics[width=#1]{figures/#2.pdf}}
\title{A Node-Referenced Column-Layered Non-Binary LDPC Decoder Without Per-Edge Origins}
\NBLauthorblock
\begin{document}
\markboth{Author preprint}{\NBLheadauthors Node-Referenced NB-LDPC Decoder}
\maketitle
\begin{abstract}
In existing column-layered TMM decoders, edges store their minimum-cost symbols as origins, and each readout entry carries a column label. A node-referenced decoder for circulant permutation array codes addresses both costs. Equal nonzero coefficients within a column give the node decision the same image in all incident checks. The edges share this reference without separate origin storage. Each row stores a few deviation entries and the XOR of its reference symbols. XORing this sum with the current reference yields the anchor symbol that satisfies the check when all other nodes take their reference values. Each row connects to only one node in the active block column, so it can zero that node's deviations by block-column index before readout without sending column labels. For the (837, 726) code over GF(32), origin storage falls to one quarter of the per-edge requirement and each readout entry omits five label bits. On each of three codes, the proposed decoder's simulated FER was lower than that of the row- and column-layered TMM comparators at their respective shared operating points. The 28~nm layout achieves 13.8~Gb/s/mm\textsuperscript{2}, 2.5 times the row-layered layout's area efficiency on the same code at the same 8-iteration limit.
\end{abstract}

\section{Introduction}
\label{sec:intro}
\IEEEPARstart{N}{on-binary} low-density parity-check (NB-LDPC) codes over GF($q$), with $q>2$, offer better error correction than binary LDPC codes at moderate block lengths~\cite{davey-1998-low-density-parity,poulliat-2008-design-regular-ldpc}. They admit quasi-cyclic constructions suitable for hardware~\cite{zhou-2009-construction-non-binary} and are candidates for error correction in storage systems, optical transmission, and space links~\cite{toriyama-2018-nonbinary-ldpc-decoder,alvarez-2020-efficient-nb-ldpc,ferraz-2022-survey-high-throughput}. Non-binary decoding, however, incurs substantial computational and storage costs. Check updates combine candidates across inputs, and messages must be retained between iterations. Existing non-binary implementations still lag their binary counterparts in throughput, power consumption, and area~\cite{ferraz-2022-survey-high-throughput}.

Prior designs reduce decoding cost by simplifying check updates and storing less message data between updates. On the computation side, extended min-sum restricts the candidates entering a combination~\cite{declercq-2007-decoding-algorithms-nonbinary,voicila-2010-low-complexity-decoding}, min-max replaces the sum of their costs with their maximum~\cite{savin-2008-min-max-decoding}, and delta-domain trellis methods and their variants organize combinations by deviations from an origin~\cite{li-2013-trellis-based-extended,lacruz-2015-simplified-trellis-min,lacruz-2016-reduced-complexity-nonbinary,pham-2021-minimal-set-trellis,pham-2023-hamming-distance-trellis,basic-set-trellis-min-max}. On the storage side, check-to-variable (C2V) message compression represents the check outputs by a few minima per row and their sources~\cite{reduction-complexity-nonbinary-ldpc-decoders,high-performance-ldpc-decoder-reduction}. In long-code designs of this kind, a posteriori probability (APP) messages account for most of the remaining storage. Row-layered column-wise trellis min-max (CW-TMM) retains only a truncated set of APP entries~\cite{choe-2025-area-efficient-non}, whereas its column-layered form reconstructs the APP on demand at each node visit~\cite{choe-2026-area-efficient-non}.

Two costs remain in this column-layered design. The first is the storage of a separate origin for each edge. A delta-domain trellis message uses its most reliable symbol as the origin~\cite{li-2013-trellis-based-extended,lacruz-2015-simplified-trellis-min}; both layered forms of CW-TMM take the first minimum element of each message. Each column-layered visit reselects and writes back one such element per edge~\cite{choe-2025-area-efficient-non,choe-2026-area-efficient-non}. At column weight $d_v$ and field order $q$, a node stores $d_v$ origins of $\log_2q$ bits each. The second cost arises from identifying the source of a minimum at the reading node. A compressed C2V message retains the source edge so that a variable node can reconstruct each edge message from its index~\cite{reduction-complexity-nonbinary-ldpc-decoders,high-performance-ldpc-decoder-reduction}. The row record stores a column label with each minimum, and the reading node needs the labels to correct the C2V costs of deviations formed using the current node's entries~\cite{choe-2025-area-efficient-non,choe-2026-area-efficient-non}. Per-edge origins increase storage; identifying sources after transfer widens every readout entry. Further savings depend on which edges can share an origin and whether the source can be identified before transfer.

Existing methods use either deviation information to form check outputs or decision information to update symbols. Basic-set trellis min-max (BS-TMM) forms a check output from a small set of basic deviations~\cite{basic-set-trellis-min-max}; relaxed min-max constructs it from a minimum basis~\cite{cai-2013-relaxed-min-max}. Multiple-vote symbol flipping instead updates symbols from hard decisions and keeps no soft-deviation record~\cite{garcaherrero-2014-multiple-vote-symbol,abdallah-2025-adaptive-multiple-attempts}. None uses the node decision in place of per-edge origins. Using the node decision as the origin changes how edge costs must be reconstructed: the decision need not minimize the cost on every edge, so a zero-cost anchor must be derived from each row's state. The decoder must also distinguish between deviation costs it can reconstruct and those it must approximate. To omit column labels from the readout word, the row must identify the current node's entries before transmission.

The proposed node-referenced column-layered trellis min-max (NR-CL-TMM) algorithm and architecture exploit two distinct code properties. Equal nonzero coefficients within a column allow a common decision reference for its edges. The circulant permutation array connects a row to just one node in the active block column, allowing the row to mask that node's deviations by block-column index. The two mechanisms and their evaluation are described below.

\begin{enumerate}
\item Node-referenced row state and the conditions under which it applies. A node uses its current decision as the reference for all its edges, eliminating the need to retain per-edge origins or any other per-edge state. Each row retains only a few single-deviation entries and the row syndrome, the sum of its reference symbols. At readout, one exclusive OR (XOR) of the row syndrome and the current node's reference yields the anchor symbol, which satisfies the row check when all other nodes take their reference values.
\item\leavevmode\clubpenalty=10000 Row-side masking. Using the current block-column index, the row sets the deviation symbols of entries from the current node to zero without filling their positions with other entries. Column labels remain in the row record but do not travel with the readout word. For deviations obtainable by combining the entries read, the truncated record determines the C2V cost; for all other deviations, the decoder converts a midpoint default cost to the C2V scale.
\item Implementation evaluation. An architecture built around an array of row record units and a set of span reconstruction units was laid out in a 28~nm process. Comparisons with existing decoding algorithms use frame error rate (FER). The hardware comparison uses published implementations and covers decoding-state storage, area, throughput, and energy.
\end{enumerate}

At 0.9~V, the 28~nm NR-CL-TMM layout achieves a die-area efficiency of 13.8~Gb/s/mm$^2$. On the same code with both decoders limited to 8 iterations, this is 2.5 times the post-layout area efficiency of the row-layered decoder~\cite{choe-2025-area-efficient-non}. The other implementations of the same code in the comparison also have lower technology-normalized area efficiencies at their respective published iteration limits.\par Section~\ref{sec:bg} examines the storage and readout costs of existing methods. The derivation of NR-CL-TMM in Section~\ref{sec:alg} is followed by the architecture in Section~\ref{sec:arch}, including state storage, the pipeline, and two key units. Section~\ref{sec:res} evaluates FERs on three codes and reports storage, post-layout area, and efficiency. The conclusions follow in Section~\ref{sec:con}.

\section{Background}
\label{sec:bg}
\subsection{Decoding Model and Code Structure}
\label{sec:bg-model}
Column-layered NB-LDPC decoding uses the variable node as the unit of update. On each visit, the decoder reads the states of the incident rows, makes a new decision, and writes the resulting deviations back to those rows. Consider a code over GF($q$), where $q=2^p$, with sparse $M\times N$ parity-check matrix $\mathbf{H}=[h_{m,v}]$. For row $m$, $\mathcal{N}(m)$ denotes the columns containing nonzero coefficients; for column $v$, $\mathcal{M}(v)$ denotes the rows containing nonzero coefficients. The cardinalities of these sets are the row weight $d_c$ and column weight $d_v$, respectively. Each nonzero coefficient $h_{m,v}$ connects check node $m$ and variable node $v$ in the Tanner graph. Along each edge, the check node sends a C2V message and receives a variable-to-check (V2C) message. An element of GF($q$) is represented by a $p$-bit vector, and addition is bitwise XOR ($\oplus$).

\begin{figure}[t]\centering\fig[80mm]{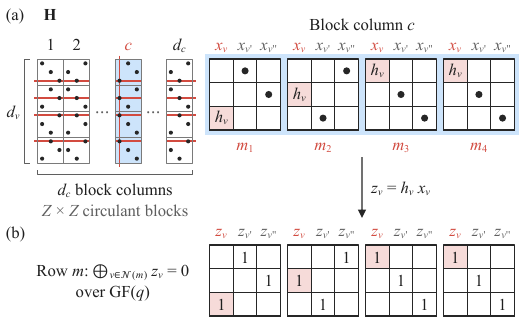}
\caption{Parity-check matrix of the code class. (a) Array of circulant permutations. (b) Image-domain representation.}\label{fig:image}\end{figure}

The quasi-cyclic codes considered here meet three structural conditions. First, $\mathbf{H}$ is an array of $Z\times Z$ circulant permutation matrices. Each check has exactly one edge in every block column, and distinct nodes in a block column do not share a row. Second, all nonzero coefficients in a column have the same value, denoted by $h_v$. Third, the column weight is constant. In the circulant permutation arrays of~\cite{zhou-2009-construction-non-binary}, subarrays without zero blocks define non-binary quasi-cyclic codes that satisfy these conditions. In Fig.~\ref{fig:image}(a), with $d_v=4$ and $Z=3$, nodes $v$, $v'$, and $v''$ in block column $c$ connect to three different rows in each block row. The $d_v$ rows incident on $v$ are denoted by $m_1,\dots,m_{d_v}$. The image of symbol $x_v$ at node $v$ is $z_v=h_vx_v$ in GF($q$). In this image-domain representation the column coefficient is absorbed into the symbol, while the nonzero positions of the matrix are unchanged, as Fig.~\ref{fig:image}(b) shows. The check for row $m$ therefore reduces to the XOR of the incident symbol images
\begin{equation}
\bigoplus_{v\in\mathcal{N}(m)}z_v=0 .
\label{eq:image}
\end{equation}
The decoder uses image-domain symbols throughout, so row write-back needs no column coefficient either.

\subsection{Delta-Domain Representation and Trellis Min-Max Decoding}
\label{sec:bg-tmm}
Truncated extended min-sum and selective min-max retain only the most reliable entries in each message~\cite{declercq-2007-decoding-algorithms-nonbinary,savin-2008-min-max-decoding}. A forward-backward recursion combines candidates from the different inputs during the check update~\cite{zhang-2011-efficient-partial-parallel}. The delta-domain representation expresses each message as deviations from its most reliable symbol. Trellis algorithms then consider only combinations in which a few inputs deviate~\cite{li-2013-trellis-based-extended,lacruz-2015-simplified-trellis-min,lacruz-2016-reduced-complexity-nonbinary,basic-set-trellis-min-max,pham-2021-minimal-set-trellis}, retaining in each row only the minima needed for its C2V messages~\cite{zhang-2011-reduced-complexity-decoder,reduction-complexity-nonbinary-ldpc-decoders,high-performance-ldpc-decoder-reduction}.

The role of the origin in the check update determines which state must persist between visits. Under binary modulation, bit $i$ of node $v$ has nonnegative cost $\pi_{v,i}$. To compute the channel cost of image symbol $z$, the decoder maps it back to a code symbol and sums the costs at positions where that symbol differs from the hard decision $\hat{x}_v$~\cite{choe-2026-area-efficient-non},
\begin{equation}
C^{\mathrm{ch}}_v(z)=\sum_{i:\ [h_v^{-1}z]_i\neq[\hat{x}_v]_i}\pi_{v,i}.
\label{eq:chc}
\end{equation}
The V2C cost $V_{m,v}(z)$ on edge $(v,m)$ is the sum of the channel cost and the C2V costs from the other rows,
\begin{equation}
V_{m,v}(z)=C^{\mathrm{ch}}_v(z)+\sum_{m'\in\mathcal{M}(v)\setminus\{m\}}C_{m',v}(z),
\label{eq:u}
\end{equation}
where $C_{m',v}$ denotes the C2V cost from each such row, as given by \eqref{eq:tmm} below. Taking the first minimum element $o_{m,v}$ of $V_{m,v}$ as the origin, let $\tau$ denote the deviation of candidate $z$ from that origin. Its differential cost is
\begin{equation}
\begin{gathered}
\Delta V_{m,v}(\tau)=V_{m,v}(o_{m,v}\oplus\tau)-V_{m,v}(o_{m,v})\ \ge 0 ,\\
\tau=z\oplus o_{m,v} .
\end{gathered}
\label{eq:delta}
\end{equation}
The differential cost is zero for a zero deviation.

To form the message from row $m$ to node $v$, trellis min-max (TMM) decoding combines deviations on the other edges by XOR, assigns each combination the maximum of its constituent costs, and takes the minimum over combinations that satisfy the row check~\cite{li-2013-trellis-based-extended,lacruz-2015-simplified-trellis-min}. Let $\beta_m$ denote the XOR sum of the origins in one row. By \eqref{eq:image}, when node $v$ takes symbol $z$, the deviations on the other edges must jointly satisfy the row check. With $v'$ ranging over $\mathcal{N}(m)\setminus\{v\}$, the resulting C2V cost is
\begin{equation}
C_{m,v}(z)=\min_{\bigoplus_{v'\neq v}\tau_{v'}=z\oplus\beta_m\oplus o_{m,v}}\ \max_{v'\neq v}\ \Delta V_{m,v'}(\tau_{v'}).
\label{eq:tmm}
\end{equation}
This C2V cost is zero if the other edges can satisfy the check by taking their respective origins. A truncated record retains only a few of the lowest-cost single-deviation entries $(v',\tau,\Delta V_{m,v'}(\tau))$ per row. Each entry identifies its source edge $v'$ so that the current node's own deviations can be distinguished at readout~\cite{choe-2025-area-efficient-non}.
Between visits, each edge therefore retains its origin $o_{m,v}$, and each row retains the origin sum $\beta_m$ and its truncated record. If the reading node identifies the source, each readout entry must also carry its column label.

\subsection{Per-Edge State and Readout Costs in Column-Layered Decoding}
\label{sec:bg-prior}
The two layered forms of CW-TMM differ in the state kept between visits. Under row layering, the node keeps a truncated APP and the row keeps a few minima with their column labels~\cite{choe-2025-area-efficient-non}. Under column layering, the node keeps bit-level channel log-likelihood ratios (LLRs) instead of an APP. Each edge still retains its first minimum element, and each row retains the sum of these elements and a few minima~\cite{choe-2026-area-efficient-non}. Column layering thus removes node APP storage, not the origins stored on the edges.

\begin{figure}[t]\centering\fig[80mm]{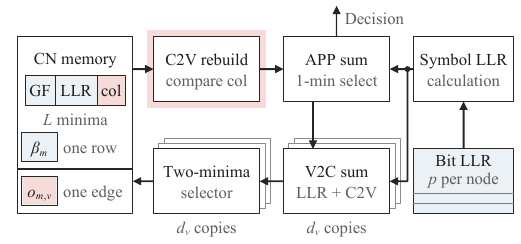}
\caption{One node visit in column-layered CW-TMM~\cite{choe-2026-area-efficient-non}.}\label{fig:ref}\end{figure}

In column-layered CW-TMM (Fig.~\ref{fig:ref}), the reader needs each edge's origin $o_{m,v}$ to reconstruct its C2V message and the column labels from the row to correct the costs of deviations that include the reader's contribution~\cite{choe-2026-area-efficient-non}. The node combines the channel information and C2V messages to make one decision, but at write-back each edge still selects a new origin from its own V2C message for the next visit.

Storing an origin for each edge requires $Nd_vp$ bits; sharing a reference across the edges of each node would reduce this to $Np$ bits. Comparing column labels at the reading node adds $\lceil\log_2 d_c\rceil$ bits to each readout entry; masking the reader's deviations at the row would avoid this transfer.
When the node decision serves as a shared reference, it need not be the lowest-cost symbol on every edge. The decoder must therefore determine an anchor for each incident row and reconstruct the corresponding deviation costs from the row record.

\section{Node-Referenced Column-Layered Trellis Min-Max Decoding}
\label{sec:alg}
\subsection{State Required for a Node Visit}
\label{sec:alg-struct}
\begin{figure}[t]\centering\fig[80mm]{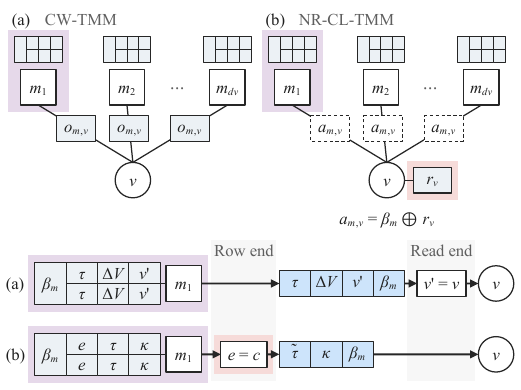}
\caption{State and readout on the Tanner graph for (a) CW-TMM and (b) NR-CL-TMM.}\label{fig:overview}\end{figure}

Equal nonzero coefficients within a column give the node decision the same image $r_v$ in every incident row, so its $d_v$ edges can share one reference symbol. In Fig.~\ref{fig:overview}, the deviation of candidate $z$ changes from $z\oplus o_{m,v}$ with a per-edge origin to $z\oplus r_v$ with the node reference. For a complete message this change of coordinates is invertible and leaves the candidates and their V2C costs unchanged. The node decision need not minimize every edge cost, however, so an edge may assign a negative cost difference relative to that decision. Clipping the difference to zero at write-back discards the candidate's cost advantage. NR-CL-TMM uses this clipping rule in all simulations in Section~\ref{sec:res-perf}.

Between visits each node retains its compressed channel information and reference $r_v$. Each row stores the sum of its references and a few single-deviation entries. This sum is the syndrome $\beta_m$ for row $m$. Removing the current node's reference from the syndrome gives the anchor $a_{m,v}$ that satisfies the check when all other nodes take their reference values:
\begin{equation}
\beta_m=\bigoplus_{v\in\mathcal{N}(m)}r_v,\qquad a_{m,v}=\beta_m\oplus r_v .
\label{eq:fold}
\end{equation}
The other nodes then have zero deviation, and the reconstructed C2V cost is zero by \eqref{eq:span}. When the decision changes to $r'_v$, each incident row need only add $r_v\oplus r'_v$ to its syndrome.
If all row syndromes are zero, the current decisions satisfy every check, so the stopping criterion requires no additional check computation. Multiple-vote symbol flipping already uses anchor symbols as candidates~\cite{garcaherrero-2014-multiple-vote-symbol}. NR-CL-TMM differs in that the edges share a node reference and each row stores the sum of its references as its syndrome.

\subsection{Node-Referenced Row State and Readout Without Column Labels}
\label{sec:alg-mech}
\begin{figure}[t]\centering\fig[80mm]{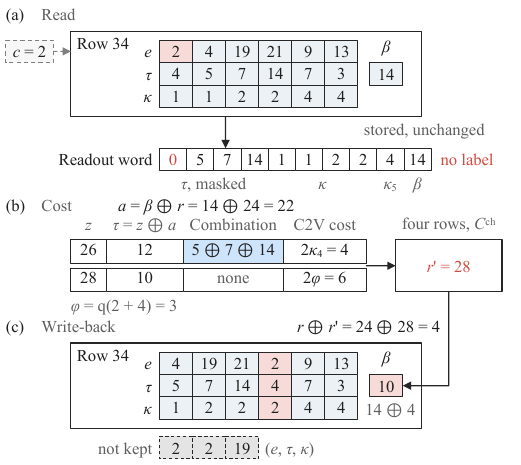}
\caption{(a) Readout, (b) cost calculation, and (c) write-back for one row during a node visit.}\label{fig:record}\end{figure}

For candidate $z$ to satisfy the check in row $m$, the deviations on the other edges must sum to $z\oplus a_{m,v}$. To estimate the min-max cost of this deviation, the row first masks the current node's own deviations; the node then reconstructs the cost from the deviations it receives, as illustrated in Fig.~\ref{fig:record}(a) and (b).

Each row stores its syndrome separately. Its record retains $n_s$ single-deviation entries in ascending order of quantized cost, with at most two per edge. Entry $(e_k,\tau_k,\kappa_k)$ gives the writer's block-column index, the deviation symbol, and its quantized cost. Block columns are numbered from 1 to $d_c$; zero denotes an empty entry. Because each row has exactly one edge in each block column, the visiting node's label $e_v$ equals the active block-column index $c$ supplied by the scheduler. Among the first $n_a$ positions, the row sets each matching deviation symbol to zero in the readout word, leaving its position, cost, and stored entry unchanged. After row-side masking, the word carries the syndrome, $n_a$ deviation symbols, and $n_a+1$ quantized costs, but no labels. The extra position supplies a cost, not another deviation.

{\leavevmode\displaywidowpenalty=10000 Let $\tilde{\tau}_1,\dots,\tilde{\tau}_{n_a}$ denote the deviation symbols read. The XOR combinations of the first $k$ symbols form their span $\mathcal{S}^{(k)}_m$ over GF(2); $\mathcal{S}_m$ denotes the span of all $n_a$ symbols. Whether the read entries can form deviation $\tau$ determines whether its cost is reconstructed from the record or obtained from a default cost $\varphi_m$. The resulting C2V cost is
\begin{equation}
C_m(\tau)=\begin{cases}0, & \tau=0,\\ 2\kappa_{k_m(\tau)}, & \tau\in\mathcal{S}_m\setminus\{0\},\\ 2\varphi_m, & \tau\notin\mathcal{S}_m,\end{cases}
\label{eq:span}
\end{equation}
where $k_m(\tau)$ is the smallest $k$ for which the nonzero deviation $\tau$ lies in $\mathcal{S}^{(k)}_m$. The cost of a combination is the maximum of its entry costs. Because entries are in cost order, the first prefix that spans $\tau$ can realize it at cost $\kappa_{k_m(\tau)}$, and no earlier prefix can realize it at all. This is therefore the minimum combination cost. As in relaxed min-max~\cite{cai-2013-relaxed-min-max}, the combinations may use multiple entries from one edge, relaxing the restriction in \eqref{eq:tmm}.\par}

For a deviation outside the span, the decoder rounds up the midpoint of the quantized costs at positions $n_a$ and $n_a+1$. Masking a deviation symbol does not remove its cost from this calculation:
\begin{align}
\varphi_m&=\mathrm{q}\big(\kappa_{n_a}+\kappa_{n_a+1}\big), \label{eq:floor}\\
\mathrm{q}(\delta)&=\min\big\{\kappa_{\max},\lfloor(\delta+1)/2\rfloor\big\}. \nonumber
\end{align}
Here $\mathrm{q}(\cdot)$ is a quantizer with step size two and saturation at $\kappa_{\max}$. Using $\kappa_{n_a+1}$ directly as a compensation value, as in truncated-message decoding~\cite{voicila-2010-low-complexity-decoding}, can overestimate the cost of an unrepresented deviation. Each edge writes at most two entries, so a deviation not written may still cost less than $\kappa_{n_a+1}$. Furthermore, if the reference symbols already satisfy the row ($\beta_m=0$), the decoder clips the readout costs and the default cost to $\kappa_{\mathrm{c}}$, with $\kappa_{\mathrm{c}}<\kappa_{\max}$. The C2V cost from that row then cannot exceed $2\kappa_{\mathrm{c}}$ for any deviation. The implementation uses $\kappa_{\mathrm{c}}=15$ and $\kappa_{\max}=31$.

\subsection{Decision, Write-Back, and Execution of NR-CL-TMM}
\label{sec:alg-whole}
The candidate set $\mathcal{Z}_v$ combines the three lowest-channel-cost symbols with the incident row anchors. Compressed channel information comprises the $p$-bit hard decision, the indices of the two most reliable bits, and reliability levels for the remaining positions. The levels give the bit costs $\pi_{v,i}$ by table lookup, with both most reliable positions assigned the highest level. The three channel symbols are the hard-decision image $\zeta_1$ and the images $\zeta_2,\zeta_3$ obtained by flipping the lowest- or second-lowest-cost bit, respectively. For each of the at most $3+d_v$ candidates, the posterior cost is
\begin{equation}
Q(z)=C^{\mathrm{ch}}_v(z)+\sum_{m\in\mathcal{M}(v)}C_m\big(z\oplus a_{m,v}\big),\qquad z\in\mathcal{Z}_v.
\label{eq:belief}
\end{equation}
The new decision $r'_v$ minimizes the posterior cost. Ties follow candidate order: $\zeta_1,\zeta_2,\zeta_3$ first, then the anchors in row order.

Write-back candidates are selected per edge, as in CW-TMM~\cite{choe-2025-area-efficient-non,choe-2026-area-efficient-non}. The V2C cost $V_{m,v}(z)$ for edge $(v,m)$ excludes that row's contribution to the posterior cost,
\begin{equation}
V_{m,v}(z)=Q(z)-C_m\big(z\oplus a_{m,v}\big).
\label{eq:v2c}
\end{equation}
After excluding the decision symbol, each edge selects the two candidates with the lowest $V_{m,v}$,
\begin{align}
\big(b_{m,1},b_{m,2}\big)&=\mathop{\mathrm{arg\,min}2}_{z\in\mathcal{Z}_v\setminus\{r'_v\}}V_{m,v}(z), \label{eq:pair}\\
\kappa_{m,j}&=\mathrm{q}\big(\max\{V_{m,v}(b_{m,j})-V_{m,v}(r'_v),0\}\big), \label{eq:quant}
\end{align}
where $\mathrm{arg\,min}2$ selects the two minima, breaking ties by candidate order. Write-back entry $j$ has deviation $b_{m,j}\oplus r'_v$ and quantized cost $\kappa_{m,j}$ for $j=1,2$. The insertion operator $\mathrm{Ins}(\mathcal{R};e,\mathcal{E})$ in Fig.~\ref{fig:record}(c) removes the old entries labeled $e$ from record $\mathcal R$, merges the remaining entries with the new set $\mathcal E$ in cost order, and retains the first $n_s$. At equal cost, existing entries precede new ones, and new entries retain their input order.

Algorithm~\ref{alg:core} applies the decision and write-back rules to groups of nodes within each block column. Nodes in a group access disjoint rows and can therefore be processed in parallel. The group index $g$ starts at zero and runs across iteration boundaries. Syndrome and entry writes have different bounded lags: group $g$ reads $\beta^{(g-\lambda_\beta)}_m$ and $\mathcal{R}^{(g-\lambda_e)}_m$, which include writes through groups $g-\lambda_\beta$ and $g-\lambda_e$, respectively. Negative indices denote the state after initialization. Both lags are fixed numbers of groups. Since $\lambda_\beta<\lambda_e$, a read can see a group's syndrome update before it sees the entries from that group.

In the pseudocode, $[k]$ selects entry $k$ on the row side.

\begin{algorithm}[t]
\caption{Node-referenced column-layered trellis min-max (NR-CL-TMM) decoding}\label{alg:core}
\raggedright
\begin{algorithmic}[1]
\REQUIRE Compressed channel information; $I_{\max}$
\ENSURE Decisions $\{h_v^{-1}r_v\}$
\STATE $r_v\gets\zeta_1$, $\forall v$; $\beta_m\gets\bigoplus_{v\in\mathcal{N}(m)}r_v$, $\mathcal{R}_m\gets\emptyset$, $\forall m$
\FOR{$v=0,1,\dots,N-1$}
\STATE $\mathcal{R}_m\gets\mathrm{Ins}\big(\mathcal{R}_m;e_v,\{(e_v,\,\zeta_2\oplus\zeta_1,\,\mathrm{q}(C^{\mathrm{ch}}_v(\zeta_2)))\}\big)$, $\forall m\in\mathcal{M}(v)$
\ENDFOR
\FOR{$t=1,\dots,I_{\max}$}
\IF{$\beta_m=0$, $\forall m$} \STATE \textbf{break} \ENDIF
\FOR{each group $g$ (nodes $v$ in parallel)}
\STATE $a_{m,v}\gets\beta^{(g-\lambda_\beta)}_m\oplus r_v$, $\forall m\in\mathcal{M}(v)$
\STATE $\mathcal{Z}_v\gets\{\zeta_1,\zeta_2,\zeta_3\}\cup\{a_{m,v}\}_{m\in\mathcal{M}(v)}$
\FORALL{$m\in\mathcal{M}(v)$}
\STATE $(e_k,\tau_k,\kappa_k)\gets\mathcal{R}^{(g-\lambda_e)}_m[k]$, $1\le k\le n_a+1$
\STATE $\tilde{\tau}_k\gets\begin{cases}0,&e_k=e_v,\\ \tau_k,&e_k\ne e_v,\end{cases}\quad 1\le k\le n_a$
\STATE $\varphi_m\gets\mathrm{q}(\kappa_{n_a}+\kappa_{n_a+1})$
\STATE $\tau=z\oplus a_{m,v}$, $z\in\mathcal{Z}_v$
\STATE $C_m(\tau)\gets\begin{cases}
   0,&\tau=0,\\
   2\kappa_{k_m(\tau)},&\tau\in\mathcal{S}_m\setminus\{0\},\\
   2\varphi_m,&\tau\notin\mathcal{S}_m .
\end{cases}$
\STATE $C_m(\tau)\gets\min\{C_m(\tau),2\kappa_{\mathrm{c}}\}$ \textbf{if} $\beta^{(g-\lambda_\beta)}_m=0$
\ENDFOR
\STATE $Q(z)\gets C_v^{\mathrm{ch}}(z)+\sum_{m\in\mathcal{M}(v)}C_m(z\oplus a_{m,v})$, $z\in\mathcal{Z}_v$
\STATE $r'_v\gets\mathop{\mathrm{arg\,min}}_{z\in\mathcal{Z}_v}Q(z)$
\FORALL{$m\in\mathcal{M}(v)$}
\STATE $V_{m,v}(z)\gets Q(z)-C_m(z\oplus a_{m,v})$, $z\in\mathcal{Z}_v$
\STATE $(b_{m,1},b_{m,2})\gets\mathop{\mathrm{arg\,min}2}_{z\in\mathcal{Z}_v\setminus\{r'_v\}}V_{m,v}(z)$
\STATE $\kappa_{m,j}\gets\mathrm{q}\big(\max\{V_{m,v}(b_{m,j})-V_{m,v}(r'_v),0\}\big)$, $j=1,2$
\STATE $\mathcal{R}_m\gets\mathrm{Ins}\big(\mathcal{R}_m;e_v,\{(e_v,\,b_{m,j}\oplus r'_v,\,\kappa_{m,j})\}_{j=1,2}\big)$
\STATE $\beta_m\gets\beta_m\oplus r_v\oplus r'_v$
\ENDFOR
\STATE $r_v\gets r'_v$
\ENDFOR
\ENDFOR
\end{algorithmic}
\end{algorithm}

\section{NR-CL-TMM Decoder Architecture}
\label{sec:arch}
\subsection{State Storage and Access Paths}
\label{sec:arch-top}
\begin{figure}[t]\centering\fig[80mm]{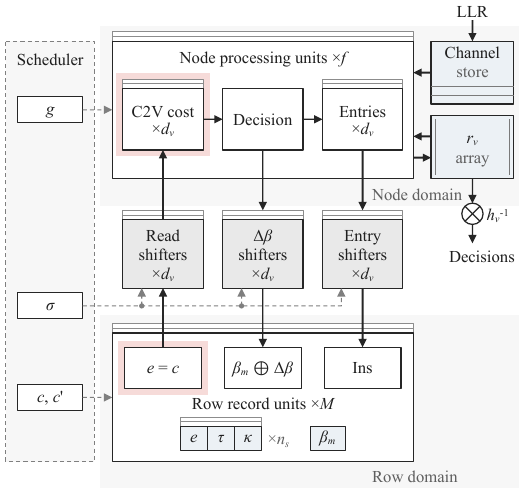}
\caption{NR-CL-TMM decoder architecture.}\label{fig:arch}\end{figure}

Row records stay in the row domain and nodes make decisions in the node domain; the edges store no state. In Fig.~\ref{fig:arch}, the channel store and reference array hold each node's compressed channel information and reference, while the row record array holds each row's syndrome and entries. Up to $f$ nodes can be processed per cycle. This implementation uses $f=16$ node processing units and divides each block column into two groups. Nodes in the same group can be processed in parallel because they access disjoint rows. The units receive row data over one read path and return updates over two write-back paths. For each group $g$, the scheduler supplies the block-column index and the cyclic shift amount $\sigma$ for each set of shifters.

{\leavevmode\displaywidowpenalty=10000 Compressed channel information resides in single-port memory macros because it is read-only during decoding. Flip-flops hold the references, which are read and written on every visit, and the row syndromes and entries, which must support updates to multiple rows in the same cycle.
A node visit need not move an entire row record. For a quantized cost width of $w_\kappa$, the readout word in Section~\ref{sec:alg-mech} has width
\begin{equation}
W_{\mathrm{r}}=n_a\,(p+w_\kappa)+w_\kappa+p,
\label{eq:word}
\end{equation}
which is independent of row weight. The read shifter aligns the words with the nodes. In the reverse direction, separate write shifters return the reference change $\Delta\beta_m=r_v\oplus r'_v$ for the syndrome update and the two new entries for write-back. The shifters provide cyclic alignment only; field-coefficient transformations remain at the node processing units and at input and output.\par}

\subsection{Eight-Stage Pipeline and Bounded Lag}
\label{sec:arch-pipe}
\begin{figure}[t]\centering\fig[80mm]{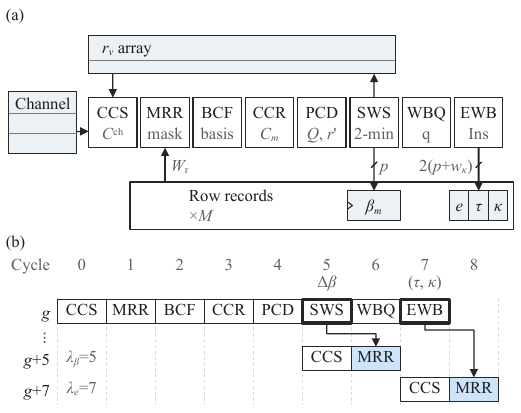}
\caption{(a) Pipeline stages and (b) bounded lag.}\label{fig:pipe}\end{figure}

The eight-stage pipeline in Fig.~\ref{fig:pipe}(a) accepts one node group per cycle because dependencies between visits pass through the row records and node references, not through feedback within a visit. Channel cost search (CCS) and masked record read (MRR) supply the inputs for basis and candidate formation (BCF) and C2V cost reconstruction (CCR). Posterior cost and decision (PCD) determines the new reference. Syndrome update and write-back selection (SWS) can then return the syndrome change, whereas the entries still pass through write-back quantization (WBQ) and entry write-back (EWB).

{\leavevmode\displaywidowpenalty=10000 Once the decision is known, the decoder returns the syndrome change and selects two candidates per edge. Their entries are written two stages later, after quantization, so later groups can form anchors from a more recent syndrome. Because a row reads before it writes in each cycle, the lag defined in Section~\ref{sec:alg-whole} is one more than the distance from row readout to the corresponding write stage. With two groups per block column in the (837, 726) code, group $g$'s syndrome and entry updates first become visible to groups $g+5$ and $g+7$, respectively: $\lambda_\beta=5$ and $\lambda_e=7$ in Fig.~\ref{fig:pipe}(b). After initialization and in the cycle following the last syndrome write of each iteration, the scheduler terminates the frame if the bitwise OR of the $M$ row syndromes is zero. The pipeline does not drain between iterations, so $I_{\max}$ iterations take
\begin{equation}
T_{\mathrm{dec}}=N_gI_{\max}+(D-1),
\label{eq:cycles}
\end{equation}
where $N_g$ is the number of node groups per iteration and $D$ is the pipeline depth.\par}

\subsection{Row Record and Span Reconstruction Units}
\label{sec:arch-units}

\begin{figure}[t]\centering\fig[80mm]{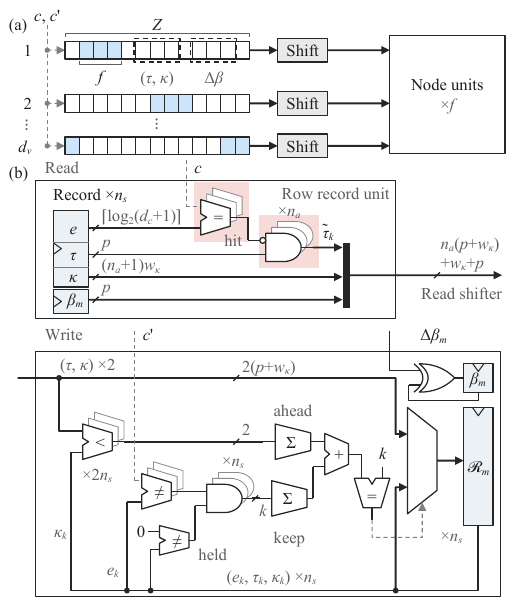}
\caption{(a) Row record array and (b) row record unit.}\label{fig:unit}\end{figure}

The row record array masks the reader's own deviations at readout and restores cost order at write-back for subsequent reconstruction. Each block row has $Z$ row record units, each holding one row's syndrome and $n_s$ entries. In Fig.~\ref{fig:unit}(a), up to $f$ units per block row serve the current group while syndrome and entry writes go to the rows accessed by earlier groups. The block-column index travels with the group, so each unit compares labels locally without a separate selection network. At readout, the unit zeros only the deviation symbol of each entry labeled with the active group's index $c$. At write-back, it removes empty entries and old entries labeled with the writer's index $c'$. The retained entries and the two incoming entries are each already sorted. The $2n_s$ comparators in Fig.~\ref{fig:unit}(b) therefore compare costs only across the two sets to determine the merged order. Both this merge and the node's per-edge selection in \eqref{eq:pair} use comparison counts rather than a sorting network.

\begin{figure}[t]\centering\fig[80mm]{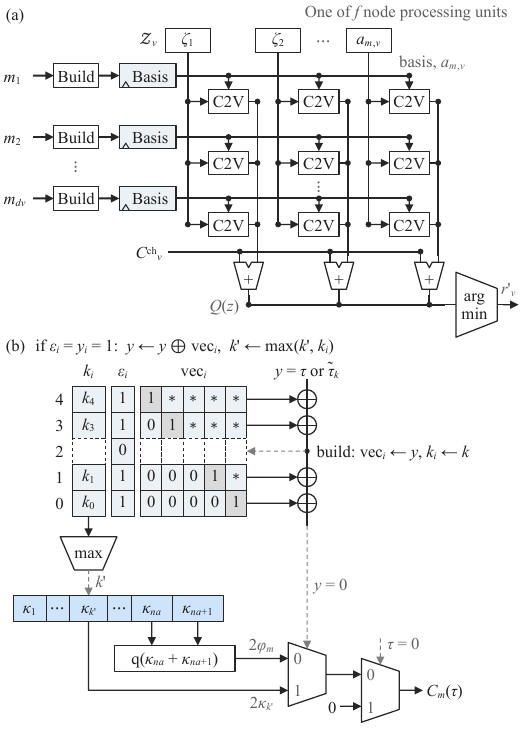}
\caption{Span reconstruction. (a) The $d_v$ units in one node processing unit. (b) A representative basis construction and query unit.}\label{fig:span}\end{figure}

{\leavevmode\clubpenalty=10000 On each visit a node-side span reconstruction unit builds one basis for its row and reuses it for up to $3+d_v$ distinct candidates. Fig.~\ref{fig:span}(a) shows one unit for each of a node's $d_v$ rows, giving $d_vf$ units in all. The unit processes deviations in cost order, extending the basis only when the current deviation lies outside the existing span and retaining its entry index. In the $p=5$ example in Fig.~\ref{fig:span}(b), construction and query both proceed from high to low, clearing a set bit by XOR when the corresponding basis vector is available. Each query takes at most $p$ steps, regardless of the number of entry combinations. For a reachable nonzero deviation, the largest index used identifies the first prefix that spans it and hence its cost in \eqref{eq:span}; a nonzero remainder selects the default-cost branch.\par}

\section{Performance and Implementation Results}
\label{sec:res}
\subsection{FER on Three Codes}
\label{sec:res-perf}
\begin{figure}[t]\centering\fig{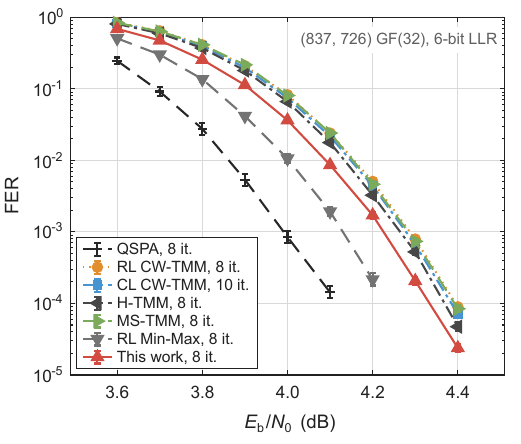}
\caption{FER for the (837, 726) code.}\label{fig:fer}\end{figure}
\begin{figure*}[t]\centering
\includegraphics[width=\textwidth]{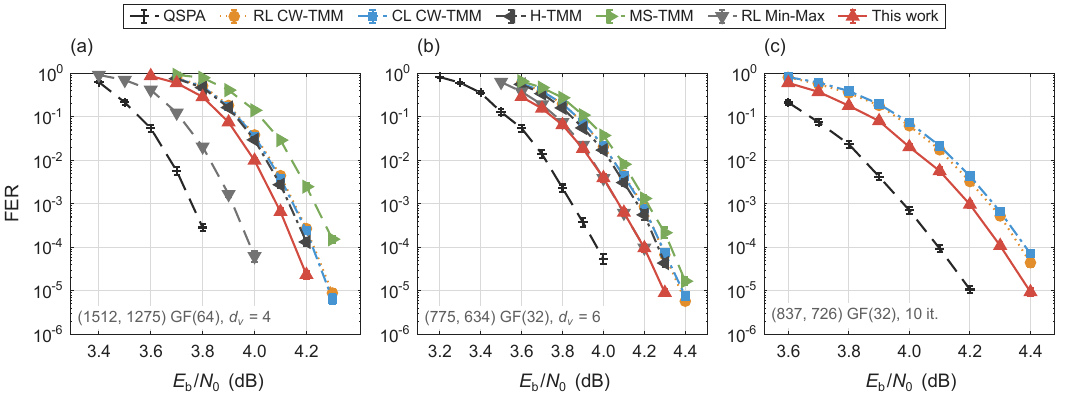}
\caption{FERs for (a) the (1512, 1275) code, (b) the (775, 634) code, and (c) the (837, 726) code. Only (c) uses a common limit of 10 iterations.}\label{fig:multi}\end{figure*}

A fixed-point model with the hardware quantization, arithmetic and read lags provides the simulated FERs. Three codes from Section~\ref{sec:bg-model} test different structural conditions. The (837, 726) GF(32) code ($d_v=4$, $d_c=27$) is the hardware code and provides the primary comparison. The (1512, 1275) GF(64) code tests cost reconstruction at a higher field order. Because $n_a$ read deviations span at most $2^{n_a}$ values, more deviations require the midpoint default cost on this code. The (775, 634) GF(32) code ($d_v=6$) tests the decoder at a higher column weight, with six edges sharing each node reference.

The simulations use binary phase-shift keying over an additive white Gaussian noise channel, with operating points specified by $E_{\mathrm{b}}/N_0$. Soft channel information is quantized to six bits. For the GF(32) codes, compressed channel information occupies 18 bits per node, quantized costs occupy five bits, and each row stores $n_s=6$ entries and reads $n_a=4$. The layered $q$-ary sum-product algorithm (QSPA)~\cite{davey-1998-low-density-parity} serves as the performance reference. Row- and column-layered CW-TMM (RL CW-TMM and CL CW-TMM)~\cite{choe-2025-area-efficient-non,choe-2026-area-efficient-non} are the principal comparators. Hamming-distance trellis min-max (H-TMM)~\cite{pham-2023-hamming-distance-trellis} and minimal-set trellis min-max (MS-TMM)~\cite{pham-2021-minimal-set-trellis} represent two other trellis methods, while row-layered min-max (RL Min-Max) without trellis truncation~\cite{savin-2008-min-max-decoding} provides an untruncated-message reference. Column-layered CW-TMM runs for at most 10 iterations in the main comparison; all other decoders run for at most 8. All stop early when every check is satisfied.

On both column-weight-four codes, NR-CL-TMM had a lower simulated FER than MS-TMM and both CW-TMM variants at their respective shared operating points [Fig.~\ref{fig:fer} and Fig.~\ref{fig:multi}(a)]. Against H-TMM, NR-CL-TMM had a lower FER at the points common to each pair of curves. On the column-weight-six (775, 634) code, NR-CL-TMM had a lower FER than either CW-TMM variant at their shared points with the channel costs scaled by 0.5 [Fig.~\ref{fig:multi}(b)]. With all three decoders limited to 10 iterations on the (837, 726) code, NR-CL-TMM again had a lower FER than either variant [Fig.~\ref{fig:multi}(c)].

{\leavevmode\clubpenalty=10000 For codes in this class with no four-cycles, a column weight of at least four rules out weight-four codewords. At column weight three, four columns support such a codeword if each of their six pairs shares a distinct check row. With a node reference, decoding can lock onto such a codeword and may exhibit an error floor, a limitation for column-weight-three codes.\par}

\subsection{State Storage and Post-Layout Area}
\label{sec:res-cost}
Summing node and row storage gives the total NR-CL-TMM state size,
\begin{equation}
S=N\big(w_{\mathrm{c}}+p\big)+M\big[n_s\big(\lceil\log_2(d_c+1)\rceil+p+w_\kappa\big)+p\big],
\label{eq:state}
\end{equation}
where $w_{\mathrm{c}}$ is the number of compressed channel bits per node. The first term counts node state, and the second counts row entries and syndromes, with one column-label value reserved for an empty entry. For the (837, 726) code, one reference per node requires 4,185 bits rather than the 16,740 bits required for per-edge origins, a saving of 12,555 bits (75\%). Including channel information and row state, the decoder stores 31,031 bits in total. As Table~\ref{tab:storage} shows, the five-bit column label stays in the row record instead of traveling with each entry.

\begin{table}[t]\centering\footnotesize\setlength{\tabcolsep}{2.2pt}
\caption{Storage and readout widths in bits for the (837, 726) GF(32) code}\label{tab:storage}
\begin{tabular}{L{0.24\columnwidth}L{0.24\columnwidth}L{0.24\columnwidth}L{0.20\columnwidth}}
\toprule
Quantity & Row-layered~\cite{choe-2025-area-efficient-non} & Column-layered~\cite{choe-2026-area-efficient-non} & This work \\
\midrule
APP storage & $837\times8\times11=73{,}656$ & 0 & 0 \\
Channel information & In APP & $Npw_{\mathrm{ch}}=25{,}110$ & 15,066 \\
Per-edge origins & In C2V & $Nd_vp=16{,}740$ & 0 \\
Node references & -- & -- & $Np=4{,}185$ \\
Origin sum or syndrome per row & -- & $Mp=620$ & $Mp=620$ \\
Row entries & C2V: 210/row, 26,040 total & No formula reported & 90/row, 11,160 total \\
Readout column labels & 5 bits/entry & 5 bits/minimum & 0 \\
\midrule
Total & 99,696 & -- & 31,031 \\
\bottomrule
\end{tabular}\par\smallskip
\parbox{0.96\columnwidth}{\footnotesize Counts for the two CW-TMM forms follow their published equations and architectures, with the channel input width $w_{\mathrm{ch}}$ set to six bits as in NR-CL-TMM.}
\end{table}

\begin{table*}[t]\centering\footnotesize\setlength{\tabcolsep}{2.0pt}
\caption{Comparison With Published Decoders}\label{tab:cmp}
\begin{tabular}{llllcccccccccc}
\toprule
Design & Year & Code & Result & Node & Supply & Quant. & Iter. & Area & Clock & Per frame & Info. tput. & Area eff.$^{\dagger}$ & FER \\
 & & & & (nm) & (V) & (bits) & limit & (mm$^2$) & (MHz) & Cycles & (Gb/s) & (Gb/s/mm$^2$) & (4.4~dB) \\
\midrule
Max-Log-QSPA\cite{high-throughput-trellis-based-layered} & 2013 & (837,726) & Layout & 90 & -- & 7 & 5 & 46.18 & 250 & 4,460 & \est{0.20} & $4\times10^{-3}$ (0.05) & -- \\
STMM\cite{lacruz-2015-simplified-trellis-min} & 2015 & (837,726) & Layout & 90 & -- & 6 & 9 & 14.75 & 238 & 1,507 & \est{0.57} & $3.9{\times}10^{-2}$ (0.40) & $9\times10^{-5}$ \\
OMO-TMM\cite{one-minimum-only-trellis-decoder} & 2015 & (837,726) & Layout & 90 & -- & 6 & 8 & 16.1 & 250 & 1,279 & \est{0.71} & $4.4{\times}10^{-2}$ (0.46) & $9\times10^{-5}$ \\
TMM-CNBMP\cite{reduction-complexity-nonbinary-ldpc-decoders} & 2015 & (837,726) & Layout & 90 & -- & 6 & 8 & 10.6 & 300 & 1,279 & \est{0.85} & 0.08 (0.83) & $1\times10^{-4}$ \\
mT-MM\cite{high-performance-ldpc-decoder-reduction} & 2016 & (837,726) & Layout & 90 & -- & 6 & 8 & 8.97 & 345 & 1,343 & \est{0.94} & 0.10 (1.08) & $1\times10^{-4}$ \\
R-TMM\cite{lacruz-2016-reduced-complexity-nonbinary} & 2016 & (837,726) & Layout & 90 & -- & 6 & 8 & 9.8 & 393 & 1,535 & \est{0.93} & $9.5{\times}10^{-2}$ (0.98) & $1\times10^{-4}$ \\
BS-TMM\cite{basic-set-trellis-min-max} & 2018 & (837,726) & Layout & 90 & -- & 5 & 8 & 7.8 & 395 & 1,311 & \est{1.09} & 0.14 (1.45) & $5\times10^{-4}$ \\
T-MM ET\cite{li-2019-efficient-high-rate} & 2019 & (837,726) & Layout & 90 & -- & 6 & 8 & 6.86 & 526 & 1,343 & \est{1.42} & 0.21 (2.14) & -- \\
MS-TMM\cite{pham-2021-minimal-set-trellis} & 2021 & (837,726) & Layout & 90 & -- & 6 & 8 & 6.05 & 521 & 1,279 & \est{1.48} & 0.24 (2.52) & $1.2\times10^{-4}$ \\
H-TMM\cite{pham-2023-hamming-distance-trellis} & 2023 & (837,726) & Layout & 90 & -- & 6 & 8 & 6.00 & 556 & 1,279 & \est{1.58} & 0.26 (2.72) & $1\times10^{-4}$ \\
RL CW-TMM\cite{choe-2025-area-efficient-non} & 2025 & (837,726) & Layout & 28 & 1.15 & -- & 8 & 0.47 & 850 & 1,185 & 2.61 & 5.56 & -- \\
\midrule
CL CW-TMM\cite{choe-2026-area-efficient-non} & 2026 & (7440,6696) & Chip & 28 & 1.1 & 8 & 10 & 1.32 & 500 & 3,800 & 4.41 & 3.34 & -- \\
\midrule
NR\mbox{-}CL\mbox{-}TMM (this work) & -- & (837,726) & Layout & 28 & 0.9 & 6 & 8 & 0.38 & 800 & 551 & 5.27 & 13.8 & $2.4\times10^{-5}$ \\
\bottomrule
\end{tabular}\par\smallskip
\parbox{0.96\textwidth}{\footnotesize Power for the 28~nm designs is 277.6~mW for NR-CL-TMM, 582~mW for RL CW-TMM, and 525~mW for CL CW-TMM (119~pJ per information bit). Areas are as reported. T-MM ET and CL CW-TMM use core area, including on-chip memory in the latter; NR-CL-TMM uses die area. FERs are also as reported; a dash indicates that the source gives no numerical value. CL CW-TMM is a chip result. Its quantization entry gives the message width, whereas its bit-level channel LLRs use five bits. $^{\dagger}$Information throughput$/$area; values in parentheses scale area to 28~nm by $(28/F)^2$, where $F$ is the original technology node. Values marked $^{*}$ are coded throughput multiplied by code rate.}
\end{table*}

\begin{figure}[t]\centering\fig[80mm]{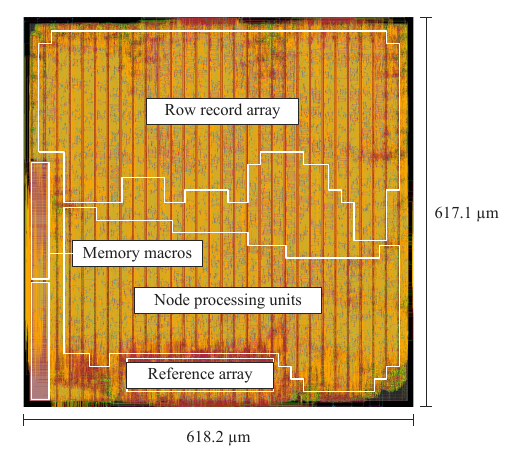}
\caption{NR-CL-TMM decoder layout (28~nm, 0.38~mm$^2$).}\label{fig:layout}\end{figure}

The NR-CL-TMM decoder for the (837, 726) GF(32) code was laid out in 28~nm CMOS using regular-threshold standard cells, targeting 800~MHz at the typical process corner, 0.9~V, and 25~$^{\circ}$C. The layout in Fig.~\ref{fig:layout} occupies 0.38~mm$^2$ of die area. The row record array, its shifters, and readout logic account for 31.2\% of die area, and the 16 node processing units account for 24.1\%.

{\leavevmode\clubpenalty=10000 NR-CL-TMM stores 31,031 bits of decoder state versus 99,696 bits for the row-layered design, about 69\% fewer (Table~\ref{tab:storage}). In the NR-CL-TMM layout, state flip-flops occupy 7.0\% of the die and compressed-channel memory macros occupy 2.7\%. Order-preserving insertion, replicated once per row, occupies 14.7\% of the die, nearly as much as all logic in the 16 node processing units (15.2\%). Storage and area therefore measure different costs: fewer state bits do not imply a proportional reduction in die area.\par}

\subsection{Throughput, Energy, and Comparison With Published Decoders}
\label{sec:res-eff}
\begin{figure}[t]\centering\fig{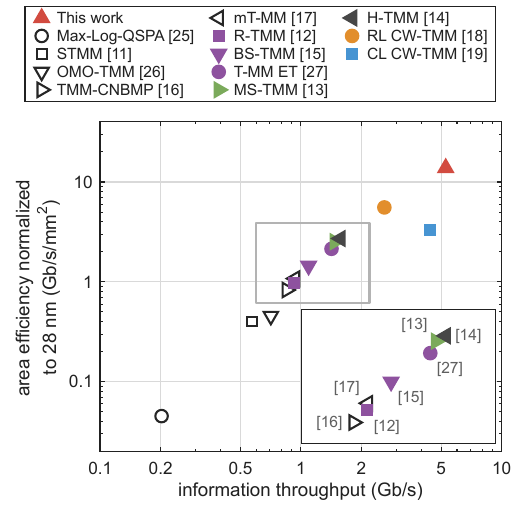}
\caption{Information throughput and normalized area efficiency by implementation.}\label{fig:eff}\end{figure}

{\leavevmode\widowpenalty=10000 At the iteration limit for the (837, 726) GF(32) code ($N_g=54$, $D=8$, $I_{\max}=8$), \eqref{eq:cycles} gives $T_{\mathrm{dec}}=439$ decoding cycles. Adding 108 cycles for soft input and four for the transition to decoding gives $T_{\mathrm{frame}}=551$ cycles. Decision output needs no separate interval because it overlaps input for the next frame. The information throughput is
\begin{equation}
\Theta=\frac{Kpf_{\mathrm{clk}}}{T_{\mathrm{frame}}}=\frac{726\times5\times800\ \text{MHz}}{551}=5.27\ \text{Gb/s},
\label{eq:thr}
\end{equation}
where $K=726$ is the number of information symbols per frame and $f_{\mathrm{clk}}$ is the clock frequency. Only information bits are counted, as in the published row- and column-layered throughputs~\cite{choe-2025-area-efficient-non,choe-2026-area-efficient-non}. Post-layout power is estimated at 277.6~mW using switching activity from gate-level decoding simulations at 4.0~dB. Energy per information bit is 52.7~pJ, and area efficiency based on die area is 13.8~Gb/s/mm$^2$.\par}

{\leavevmode\widowpenalty=10000 Apart from the two column-layered entries, Table~\ref{tab:cmp} lists row-layered implementations on the same code: Max-Log-QSPA~\cite{high-throughput-trellis-based-layered}, simplified TMM variants~\cite{lacruz-2015-simplified-trellis-min,one-minimum-only-trellis-decoder,reduction-complexity-nonbinary-ldpc-decoders,high-performance-ldpc-decoder-reduction,lacruz-2016-reduced-complexity-nonbinary,basic-set-trellis-min-max,li-2019-efficient-high-rate,pham-2021-minimal-set-trellis,pham-2023-hamming-distance-trellis}, and RL CW-TMM~\cite{choe-2025-area-efficient-non}. Fig.~\ref{fig:eff} compares area efficiency normalized to 28~nm. The closest comparison is with the 28~nm row-layered CW-TMM layout on the same code at the same 8-iteration limit. At similar clock frequencies, NR-CL-TMM processes half a block column per cycle and needs 551 cycles per frame, compared with 1,185 for row-layered CW-TMM. The NR-CL-TMM die occupies 0.38~mm$^2$; the row-layered layout reports 0.47~mm$^2$. Together the shorter frame interval and smaller area give NR-CL-TMM an area efficiency of 13.8~Gb/s/mm$^2$, 2.5 times the comparator's 5.56~Gb/s/mm$^2$. The 90~nm implementations reach at most 2.72~Gb/s/mm$^2$ after normalization. NR-CL-TMM uses 52.7~pJ per information bit at 0.9~V; row-layered CW-TMM uses 223~pJ at 1.15~V.\par}

\section{Conclusion}
\label{sec:con}
NR-CL-TMM reduces both state storage and row-to-node traffic in column-layered NB-LDPC decoding. For storage, the node decision provides one reference for all incident edges, and each row retains a syndrome and a few single-deviation entries; no per-edge origin is needed. On the transfer path, the active block-column index lets the row mask the reading node's own deviations before transmission, so the reconstruction fields need no column labels. For a deviation in the span, the reconstruction unit obtains the C2V cost from the entries read. Outside that span, the unit converts the midpoint default cost into a C2V cost.

For the (837, 726) GF(32) code, sharing the node reference reduces origin storage from 16,740 to 4,185 bits, and row-side masking saves five column-label bits per readout entry. On each of the three codes tested, the simulated FER was lower than that of each row- or column-layered TMM comparator at their common operating points. In 28~nm at 0.9~V, the post-layout decoder occupies 0.38~mm$^2$ and delivers 5.27~Gb/s of information throughput. Post-layout power calculated from gate-level switching activity is 277.6~mW. With both iteration limits set to 8, the die-area efficiency is 2.5 times that of the row-layered reference implementation for the same code. For area-constrained storage applications using high-rate codes, these two changes reduce the number of origins to store and the number of bits to transfer at each readout.

\makeatletter\let\NBLthebibliography\thebibliography
\renewcommand{\thebibliography}[1]{\NBLthebibliography{#1}\widowpenalty=10000\clubpenalty=10000\@clubpenalty=10000}
\makeatother
\providecommand{\NBLtriggerref}{15}%
\IEEEtriggeratref{\NBLtriggerref}%

\end{document}